\documentclass[acmsmall]{acmart}

\usepackage{booktabs}
\usepackage{multirow}
\usepackage{pifont}
\usepackage{url}
\usepackage{xcolor}
\usepackage{hyperref}
\usepackage{graphicx}

\usepackage{textcomp}
\usepackage[T1]{fontenc}
\usepackage{xcolor}
\usepackage{listings}
\usepackage[most]{tcolorbox}
\usepackage{newfloat}
\usepackage{enumitem}

\usepackage{tabularx}
\usepackage{colortbl} 

\usepackage{amsmath}

\usepackage[most]{tcolorbox}

\newcommand{\finding}[2]{
  \begin{tcolorbox}[
    colback=gray!10,   
    colframe=gray!70, 
    boxrule=0pt,       
    borderline west={2pt}{0pt}{gray}, 
    sharp corners,      
    enhanced
  ]
  \textbf{Answering #1:} #2
  \end{tcolorbox}
}

\lstdefinestyle{compactcode}{
language=C,
upquote=true,             
basicstyle=\ttfamily\fontsize{7.2pt}{8.0pt}\selectfont,
keywordstyle=\color{blue!70!black}\bfseries,
commentstyle=\color{green!40!black}\itshape,
stringstyle=\color{orange!70!black},
numbers=none,
breaklines=true, 
breakatwhitespace=false, 
showstringspaces=false, 
tabsize=2,      
frame=none,
aboveskip=0pt,
belowskip=0pt,
columns=fullflexible,
keepspaces=true
}

\newtcblisting{fullfilecode}[2][]{
enhanced,
arc=1.0mm,
outer arc=1.0mm,
boxrule=0.4pt,
colframe=black!18,
colback=black!1,
colbacktitle=gray!12,
coltitle=black,
fonttitle=\ttfamily\fontsize{7.2pt}{8.0pt}\selectfont\bfseries,
title={#2},
toptitle=0.6mm, 
bottomtitle=0.6mm,
left=0.8mm,
right=0.8mm,
top=0.4mm,
bottom=0.4mm,
boxsep=0pt, 
listing only,
listing options={style=compactcode},
#1
}

\lstdefinestyle{reportlog}{
  upquote=true,             
  basicstyle=\ttfamily\fontsize{6.8pt}{7.8pt}\selectfont, 
  columns=fullflexible,
  breaklines=true,
  breakatwhitespace=false,
  showstringspaces=false,
  keepspaces=true,
  numbers=none,
  keywordstyle=\color{black}, 
  commentstyle=\color{black},
  stringstyle=\color{black},
  emph={ERROR, WARNING, CRITICAL, BUG, failed},
  emphstyle=\bfseries\color{red!70!black},
  extendedchars=true,
  literate={_}{{\textunderscore}}1 {~}{{\textasciitilde}}1, 
  escapeinside={(*@}{@*)},
}

\definecolor{myblue}{HTML}{B5D5FF}

\newtcolorbox{textbox}[2][]{
  enhanced,
  arc=0.5mm,
  outer arc=0.5mm,
  boxrule=0.5pt,
  colframe=myblue!40!gray,
  colback=myblue!10!white,
  colbacktitle=myblue!20!,
  coltitle=black,
  fonttitle=\ttfamily\fontsize{7.5pt}{8.5pt}\selectfont\bfseries,
  title={#2},
  toptitle=0.6mm,
  bottomtitle=0.6mm,
  left=1mm,
  right=1mm,
  top=0.8mm,
  bottom=0.8mm,
  boxsep=0.5mm,
  before upper={\parindent0pt},
  fontupper=\fontsize{7pt}{7.8pt}\selectfont, 
  #1
}

\newtcblisting{reportbox}[2][]{
  enhanced,
  arc=0.5mm,
  outer arc=0.5mm,
  boxrule=0.5pt,
  colframe=purple!30!gray, 
  colback=purple!2!white, 
  colbacktitle=purple!10!,
  coltitle=black,
  fonttitle=\ttfamily\fontsize{7.5pt}{8.5pt}\selectfont\bfseries,
  title={#2},
  toptitle=0.6mm,
  bottomtitle=0.6mm,
  left=1mm,
  right=1mm,
  top=0.5mm,
  bottom=0.5mm,
  boxsep=0pt, 
  listing only,
  listing options={style=reportlog},
  #1
}

\newtcblisting{logbox}[2][]{
  enhanced,
  arc=0.5mm,
  outer arc=0.5mm,
  boxrule=0.5pt,
  colframe=green!25!gray,       
  colback=green!2!white,        
  colbacktitle=green!10!,
  coltitle=black,
  fonttitle=\ttfamily\fontsize{7.5pt}{8.5pt}\selectfont\bfseries,
  title={#2},
  toptitle=0.6mm,
  bottomtitle=0.6mm,
  left=1mm,
  right=1mm,
  top=0.5mm,
  bottom=0.5mm,
  boxsep=0pt, 
  listing only,
  listing options={style=reportlog},
  #1
}

\newtcblisting{syscallbox}[2][]{
  enhanced,
  arc=0.5mm,
  outer arc=0.5mm,
  boxrule=0.5pt,
  colframe=blue!20!gray,       
  colback=blue!2!white,        
  colbacktitle=blue!10!,
  coltitle=black,
  fonttitle=\ttfamily\fontsize{7.5pt}{8.5pt}\selectfont\bfseries,
  title={#2},
  toptitle=0.6mm,
  bottomtitle=0.6mm,
  left=1mm,
  right=1mm,
  top=0.5mm,
  bottom=0.5mm,
  boxsep=0pt, 
  listing only,
  listing options={style=reportlog},
  #1
}
\newcommand{\logln}[1]{%
  \makebox[2.8em][r]{\textcolor{gray}{\scriptsize #1}\hspace{0.8em}}%
}

\newcommand{\toolname}{\textsc{CoHiKer++}}
\newcommand{\toololdname}{\textsc{CoHiKer}}

\newcommand{\agentless}{\textit{Agentless}}
\newcommand{\linuxfl}{\textit{LinuxFL+}}

\newcommand{\irfl}{\texttt{PathIdea}}

\definecolor{groupC}{HTML}{003153} 
\definecolor{groupB}{HTML}{7A4171} 
\definecolor{groupA}{HTML}{8B4513} 

\setcopyright{none}
\renewcommand\footnotetextcopyrightpermission[1]{} 

\AtBeginDocument{%
  }
    
\begin{document}

\title{\toolname{}: Towards End-to-End Linux Kernel Fault Repair}

\author{Dong Wang}
\email{dong_w@tju.edu.cn}
\affiliation{%
  \institution{School of Computer Software, Tianjin University}
  \city{Tianjin}
  \country{China}
}

\author{Yesong Pang}
\email{pangyesong_0503@tju.edu.cn}
\affiliation{%
  \institution{School of Computer Software, Tianjin University}
  \city{Tianjin}
  \country{China}
}

\author{Haichi Wang}
\email{wanghaichi@tju.edu.cn}
\affiliation{%
  \institution{School of Computer Software, Tianjin University}
  \city{Tianjin}
  \country{China}
}

\author{Yingquan Zhao}
\email{zhaoyingquan@tju.edu.cn}
\affiliation{%
  \institution{School of Cybersecurity, Tianjin University}
  \city{Tianjin}
  \country{China}
}

\author{Mei Yu}
\email{yumei@tju.edu.cn}
\affiliation{%
  \institution{School of Computer Science and Technology, Tianjin University}
  \city{Tianjin}
  \country{China}
}

\author{Junjie Chen}
\email{junjiechen@tju.edu.cn}
\authornote{Corresponding Author.}
\affiliation{%
  \institution{School of Computer Software, Tianjin University}
  \city{Tianjin}
  \country{China}
}

\begin{abstract}
Automated Linux kernel repair remains challenging because identifying faulty code does not directly translate into generating correct patches. Existing approaches largely address fault localization and repair separately, leaving valuable root-cause evidence underutilized. 
To improve fault localization, we previously proposed \toololdname{}, which leverages contrastive reasoning over passing and failing executions to identify faulty code and its underlying causes. 
However, it stops at localization without translating such evidence into executable repairs. 
To bridge this gap, we propose \toolname{}, extending \toololdname{} into an end-to-end Linux kernel fault repair framework. 
It introduces two complementary knowledge bases capturing historical repair strategies and reusable code transformations. 
Building on these knowledge sources, a multi-agent workflow leverages localization evidence to construct repair hypotheses and generate candidate patches, iteratively refining them through validation feedback. 
We evaluate \toolname{} on an extended Linux kernel bug dataset. 
Experimental results show that \toolname{} outperforms the strongest localization baselines by 4.42\% and 26.21\% in file- and method-level Top@1 accuracy, respectively. 
More importantly, it improves repair rate by 77.78\% over Agentless and patch correctness by 144.83\% over SWE-agent, demonstrating the effectiveness of integrating fault localization evidence with knowledge-guided automated repair.
\end{abstract}



\maketitle

\section{Introduction}
The Linux kernel is one of the largest and most complex software systems, serving as the foundation of numerous computing platforms ranging from mobile devices to cloud infrastructures and supercomputers~\cite{linux_kernel_40m, wang2025empirical, tian2026characterizing}.
Over decades of continuous development, it has evolved into a codebase exceeding tens of millions of lines of code, incorporating thousands of developers and hundreds of tightly coupled subsystems.
To improve kernel reliability, modern fuzzing frameworks such as Syzkaller~\cite{syzkaller} continuously generate large numbers of kernel crashes, enabling developers to discover previously unknown vulnerabilities and functional defects.
However, while bug discovery has become increasingly automated, repairing these crashes remains largely a manual and time-consuming process that demands substantial expertise in kernel internals~\cite{li2025yesterday}.
Consequently, automated Linux kernel repair has become an increasingly important research problem for improving the reliability and maintainability of operating systems.

Recent advances in Automated Program Repair (APR), particularly those driven by Large Language Models (LLMs), have significantly improved repair effectiveness for application software~\cite{zhang2024systematic, huang2024evolving, renzullo2025automated}. 
Building upon earlier LLM-based repair techniques, agent-based frameworks, such as SWE-agent~\cite{yang2024swe} and RepairAgent~\cite{bouzenia2025repairagent}, further enhance repair capability by orchestrating iterative reasoning over bug reports, execution feedback, repository context, and source code to generate high-quality patches for real-world software defects. 
Their remarkable performance on benchmarks such as SWE-bench~\cite{jimenez2024swe} highlights the growing potential of LLMs for end-to-end program repair.
Nevertheless, directly adapting these approaches to the Linux kernel remains highly challenging, as effective repair requires reasoning over complex kernel semantics, tightly coupled subsystems, and large-scale low-level code.

A key obstacle to Linux kernel repair is the absence of accurate fault localization. 
Unlike application-level repair scenarios, where issue descriptions, failing tests, or repository retrieval often implicitly constrain the buggy implementation, Linux kernel crashes typically provide only crash reports and reproducing programs. 
Due to asynchronous execution, indirect control flows, and cross-subsystem interactions, the observed failure may occur far from the actual faulty implementation, creating a substantial semantic gap between crash symptoms and repair locations~\cite{tian2026characterizing}. 
As a result, repair models must retrieve and reason over an enormous codebase with little guidance regarding the true repair site, substantially increasing both retrieval complexity and patch generation difficulty.
Recent works in Linux kernel fault localization have substantially alleviated this bottleneck.
For example, \citet{zhou2025benchmarking} proposed LinuxFL+, which improves kernel fault localization by augmenting LLM-based agents with directory-aware expansion and potential-cause expansion, leveraging repository structure and Linux kernel mailing lists to identify suspicious files.
However, its reliance on static reasoning and limited kernel-specific semantic understanding restricts its localization effectiveness and scalability.

To address these limitations, we previously proposed \toololdname{} \cite{wang2026betterlinuxkernelfault}, which establishes the state of the art for Linux kernel fault localization. 
\toololdname~introduces contrastive reasoning to distinguish fault-relevant behaviors by comparing failing executions with automatically generated passing scenarios, enabling the model to bridge the semantic gap between observed crash symptoms and their underlying root causes. 
It further employs hierarchical context analysis to progressively refine suspicious locations from files to methods, allowing the LLM to reason over fine-grained kernel semantics while effectively managing the enormous search space and context limitations of the Linux kernel.
Extensive experiments demonstrate that \toololdname~ consistently outperforms existing localization techniques in both localization accuracy and efficiency, producing precise localization results together with rich semantic evidence for downstream debugging.
Despite its superiority, \toololdname~does not propagate this information to downstream repair. 
As a result, localization and repair remain decoupled, preventing high-quality localization from fully benefiting automated Linux kernel debugging.

Motivated by this gap, we extend \toololdname~into \toolname{}, an end-to-end framework that bridges Linux kernel fault localization and automated repair.
Specifically, \toolname{} introduces a knowledge-guided multi-agent framework that transforms fault localization evidence into executable kernel patches. It constructs two complementary knowledge bases: a case-level semantic knowledge base that captures repair strategies from historical repair cases, and an implementation-pattern syntactic knowledge base that preserves reusable code transformations. 
Guided by these knowledge sources, \toolname{} employs a Planner–Generator–Reviewer–Analyst workflow to iteratively construct and validate repairs. The Planner combines localization evidence with historical repair cases to formulate repair hypotheses, while the Generator leverages relevant implementation patterns to synthesize candidate patches. The Reviewer filters implausible candidates before kernel validation, and the Analyst uses validation feedback to refine implementations, revise hypotheses, or explore alternative repair locations. Together, these mechanisms integrate localization-guided reasoning, historical repair knowledge, and executable validation into an iterative kernel repair process.

We evaluate \toolname{}  on 210 reproducible Linux kernel bugs collected from KGYM and syzbot, comparing it against representative fault localization and automated repair approaches under a realistic setting without ground-truth fault locations. For fault localization, \toolname{}  achieves Top@1 accuracies of 56.19\% at the file level and 36.67\% at the method level, outperforming the strongest baselines by 2.38 and 7.62 percentage points, respectively. More importantly, \toolname{}  successfully generates validation-passing patches for 144 bugs (68.57\%), including 71 semantically correct repairs.
Compared with the strongest repair baselines, \toolname{}  improves repair rate and patch correctness by 77.78\% and 144.83\%, respectively.
The ablation study confirms the contributions of the key components, including the two complementary knowledge bases and the agent-based iterative repair workflow, to the overall repair effectiveness.
An additional evaluation on post-cutoff kernel bugs further demonstrates that \toolname{}  maintains its repair effectiveness on newly reported faults.

\smallskip
\noindent
\textbf{Contributions.} The main contributions of this paper are summarized as follows:
\begin{itemize}
    \item We propose \toolname{}, a unified framework that integrates contrastive fault localization and automated repair for end-to-end Linux kernel fault resolution.
    \item We develop a knowledge-guided multi-agent repair approach that combines complementary historical repair knowledge with coordinated reasoning for effective patch generation.
    \item We conduct a comprehensive evaluation of \toolname{}, demonstrating its effectiveness in Linux kernel fault localization and repair, including on newly reported bugs.
    To support future research, we have released the replication package publicly.\footnote{https://github.com/ctrlcvmaster6688/KERNEL-REPAIR}
\end{itemize}

\smallskip
\noindent
\textbf{Paper Extension.} This paper substantially extends our previous work, \toololdname{}, published at the 48th International Conference on Software Engineering (ICSE 2026). The key extensions are summarized as follows:
(I) \textbf{Extension from fault localization to automated repair}. While \toololdname{} focuses on identifying faulty code through contrastive reasoning, \toolname{} extends its scope to end-to-end Linux kernel fault repair.
(II) \textbf{Development of a knowledge-guided multi-agent repair approach}. We introduce two complementary knowledge bases capturing historical repair strategies and reusable code transformations, together with a multi-agent workflow that supports effective automated repair.
(III) \textbf{Extensive evaluation of automated repair.}
Beyond fault localization, we evaluate the repair effectiveness of \toolname{} on 210 reproducible Linux kernel bugs, investigate the relationship between localization accuracy and repair effectiveness, and assess the contributions of key components.

\section{Approach}
\label{sec:method}
\begin{figure*}[t]
    \centering
    \includegraphics[width=\textwidth]{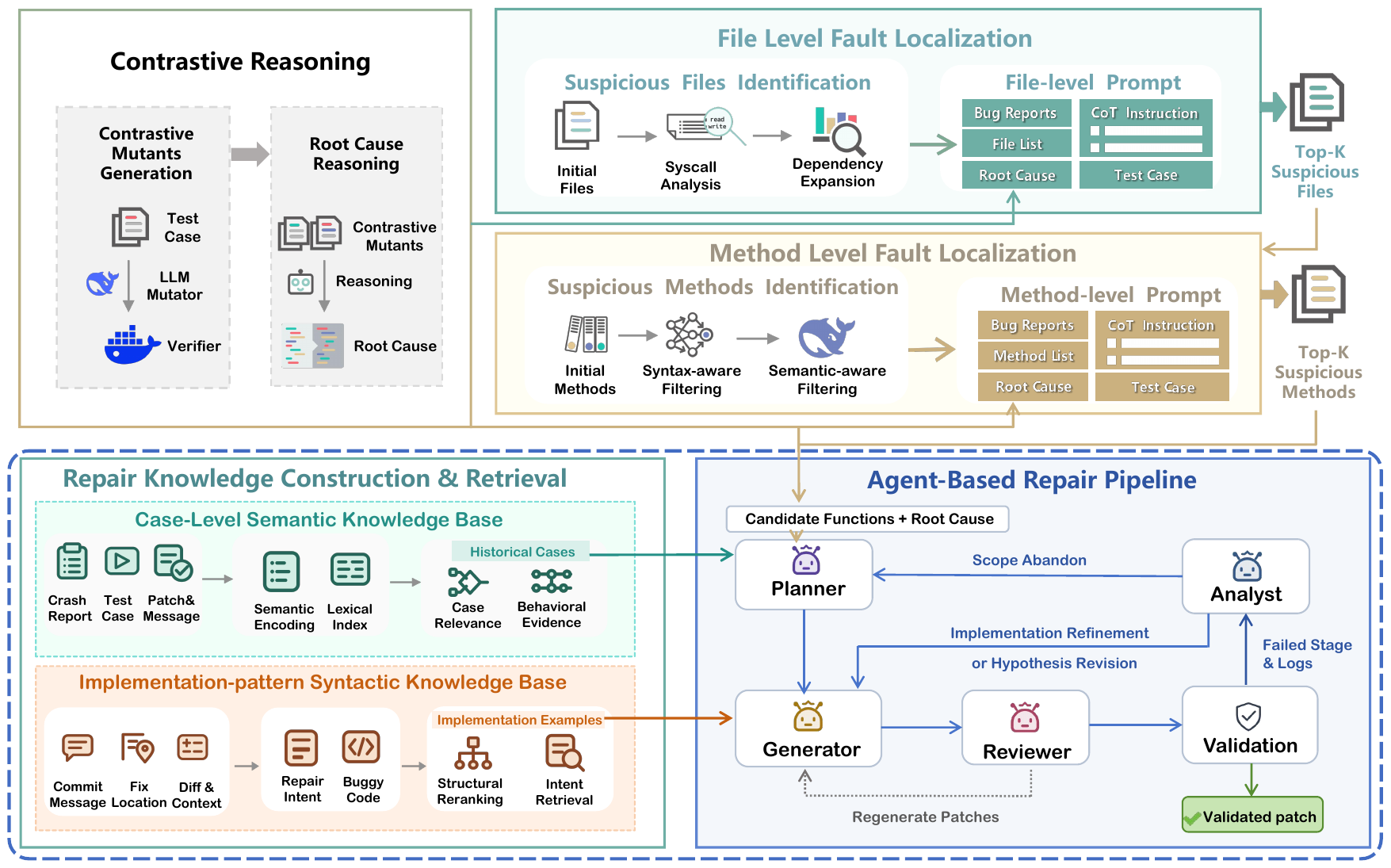}
    \caption{Overview of \toolname{}, an end-to-end Linux kernel repair framework.}
    \label{fig:overview}
\end{figure*}

We present \toolname{}, an extension of \toololdname{} that closes the loop from fault localization to validated Linux kernel repair. 
Figure~\ref{fig:overview} presents its overall workflow.
First, given a kernel bug report and its reproducing test case, \toolname{} performs contrastive reasoning and hierarchical localization to produce localization evidence: a Top-$10$ function list and an interpretable root-cause explanation. Second, the repair stage contains two modules. \emph{Knowledge base construction} builds a case-level semantic knowledge base from complete historical failure events and an implementation-pattern syntactic knowledge base from localized kernel-fixing commits. 
The \emph{four-agent repair} then consumes the localization evidence and these two knowledge bases: the Planner uses case-level semantic evidence to form repair hypotheses; the Generator uses implementation-pattern syntactic evidence and local kernel context to synthesize patches; and the Reviewer and Analyst respectively validate candidates and route validation feedback. The repair loop iterates until it obtains a validated patch.

\subsection{Contrastive Reasoning}
\label{ref:reasoning}

\toolname{} incorporates a contrastive reasoning component that infers failure-relevant root causes by analyzing reproducing programs together with contrastive execution outcomes. This component consists of two sequential stages: contrastive mutant generation and root-cause reasoning.

\toolname{} first constructs a set of contrastive mutants through mutation analysis. 
Unlike traditional mutation testing, which is primarily used to evaluate test suite quality, mutation analysis here serves as a mechanism for identifying fault-relevant elements in test cases by observing which mutations cause the failure to disappear (i.e., pass) or persist (i.e., fail). 
Since Linux kernel syscalls exhibit complex parameter dependencies and semantic constraints, manually designed mutation operators often produce invalid or semantically inconsistent variants.
\toolname{} therefore employs an LLM-based mutator to generate semantically valid, minimally modified test cases while preserving the overall execution structure.
The prompt employed in \toolname{} consists of a system instruction, task description, and output specification. 
Following common prompting practices, it employs Chain-of-Thought (CoT) prompting to encourage step-by-step reasoning during mutation generation.

Given a failing test case, the LLM is prompted to (1) analyze the execution conditions under which the crash is triggered, (2) identify the syscall operations and corresponding parameters most likely responsible for the failure, and (3) propose minimal modifications to these parameters (e.g., file descriptors or pointers) that may suppress the crash while preserving the original execution semantics.
Guided by these suggestions, \toolname{} constructs contrastive mutants through fine-grained syscall parameter mutations. This design is motivated by two considerations. First, coarse-grained mutations (e.g., modifying or replacing entire syscall instructions) are prone to disrupting data dependencies and execution flow, making it difficult to isolate failure-relevant behaviors. 
Second, parameter-level mutations provide finer-grained causal evidence, as syscall arguments are closely associated with specific kernel functionalities while requiring fewer semantic changes.
Each generated mutant is executed to determine whether the original failure persists.
The mutation process continues until a sufficiently informative contrastive set is obtained, consisting of the original failing test and three passing mutants by default, striking a balance between reasoning quality and the context limitations of the subsequent root-cause analysis.

Using the generated contrastive mutants, \toolname{} performs root-cause reasoning by contrasting the semantic differences between the failing execution and its passing variants. 
This stage is driven by an LLM with a dedicated reasoning prompt.
Specifically, the LLM (1) analyzes the failing test to identify the exercised kernel subsystems and functionalities, (2) examines the passing mutants to determine how parameter modifications alter kernel behavior and suppress the failure, and (3) contrasts the failing and passing executions to isolate behavioral differences that consistently correlate with crash manifestation.
Based on these observations, \toolname{} infers an interpretable root cause that captures the kernel-level conditions responsible for the failure. By grounding localization in behavioral evidence rather than lexical similarity, contrastive reasoning enables more accurate and causally meaningful fault localization.

\subsection{File-Level Fault Localization}
\label{sec:file-localization}
Although contrastive reasoning provides valuable insights into the potential root cause, accurately mapping these insights to the massive Linux kernel codebase remains challenging. To address this challenge, \toolname{} adopts a hierarchical localization strategy that progressively narrows the search space from files to methods. The key idea is to exploit the complementary granularity of different localization stages: file-level analysis efficiently identifies relevant kernel regions, while method-level analysis further pinpoints the faulty implementation.

At the file level, \toolname{} first constructs a candidate set by integrating runtime evidence with semantic analysis. 
Files appearing in the crash report are used as initial candidates, as they directly reflect the execution path associated with the failure. 
However, crash traces are often incomplete due to asynchronous execution, delayed state corruption, and indirect fault propagation, causing the actual faulty files to be absent from the observed trace. 
To recover such missing candidates, \toolname{} further analyzes the failing test case from two complementary perspectives:
\begin{itemize}
    \item \textbf{System call analysis} identifies kernel files semantically associated with the invoked syscalls. Specifically, LLMs are employed to bridge the gap between syscall interfaces and their underlying kernel implementations, which is challenging for conventional static analysis due to extensive macro expansions, conditional compilation, and indirect dispatch mechanisms. For example, a file-related syscall may involve multiple subsystems, such as filesystem operations and memory management, whose relationships are difficult to recover solely from syntactic dependencies.
    \item \textbf{Dependency expansion} captures functional relationships among kernel files beyond explicit call dependencies. By reasoning over file semantics and kernel functionality, the LLM identifies potentially related modules that may contribute to the failure. For instance, file opening operations may involve not only fs/open.c but also security-related checks implemented in separate subsystems, forming semantic dependencies that are difficult to capture through static analysis alone.
\end{itemize}
Based on these analyses, \toolname{} builds a comprehensive suspicious-file set consisting of (1) files extracted from crash traces, (2) files associated with invoked syscalls, and (3) semantically related files identified through dependency expansion. 
Rather than aggressively pruning candidates at this stage, \toolname{} adopts a conservative expansion strategy because missing a relevant file may prevent subsequent method-level localization from discovering the actual fault location. This strategy provides a broader yet semantically grounded candidate space for downstream fine-grained localization.
Compared with scanning the entire kernel codebase, \toolname{}'s file-level localization substantially reduces the search space, improving efficiency while keeping the analysis within the context limitations of LLMs.

To further prioritize the most relevant files, \toolname{} ranks suspicious files according to their relevance to the failure.
Specifically, \toolname{} leverages the contrastive reasoning results described in Section~\ref{ref:reasoning}, together with the crash report and inter-file dependency information, to guide an LLM-based ranking process. The ranking prompt defines an expert debugging role and adopts CoT prompting to encourage structured analysis.
The LLM first analyzes the crash characteristics, inferred root cause, and relationships among candidate files, then summarizes the functionality of each file and estimates its relevance to the failure. The resulting Top-$k$ suspicious files are forwarded to the method-level localization stage, enabling fine-grained reasoning over a substantially reduced search space.

\subsection{Method-Level Fault Localization}
\label{sec:method-localization}
While file-level localization narrows the search space substantially, a suspicious kernel file still contains dozens of methods on average, making direct method-level analysis inefficient. 
To further identify the faulty implementation, \toolname{} performs method-level localization through progressive candidate refinement. Specifically, it combines two complementary filtering strategies: (1) syntax-aware filtering, which removes unlikely candidates based on code-level characteristics, and (2) semantic-aware filtering, which evaluates the functional relevance of methods with respect to the observed failure.

\textbf{Syntax-Aware Filtering.} 
\toolname{} first applies a lightweight defect prediction model to identify methods that are more likely to contain faults based on their syntactic characteristics. 
Specifically, we adopt a multi-task multilayer perceptron model (MLP)~\cite{rosenblatt1958perceptron, sun2020learning}, a widely used approach for defect prediction and candidate reduction in fault localization~\cite{sohn2017fluccs}. 
Following existing practices, we collect historical Linux kernel defects and extract method-level features to construct a kernel-specific defect prediction dataset. 
The selected features cover various categories of code characteristics and have been widely validated in prior defect prediction studies~\cite{kapur2018estimating, pascarella2019fine, nagappan2006mining, kim2015remi}.
Specifically, each faulty or non-faulty kernel method is represented as a feature vector derived from these metrics and labeled according to whether it is associated with historical defects. 
The MLP model is then trained to distinguish faulty methods from non-faulty ones. 
During localization, the trained model evaluates methods contained in the Top-$k$ suspicious files identified by file-level fault localization and assigns each method a defect likelihood score. \toolname{} retains highly ranked candidates (i.e., the top 80\%) for subsequent semantic analysis, thereby reducing the number of methods requiring expensive LLM-based reasoning.

\textbf{Semantic-Aware Filtering.} The remaining candidates are further refined according to their semantic relevance to the failure. For each candidate method, \toolname{} employs an LLM to generate a concise functional summary based on its name, signature, and implementation context. These summaries provide semantic representations that complement structural features and enable reasoning about whether a method is related to the observed failure. 
\toolname{} then evaluates each method by jointly considering the generated method summary, the bug report, and the file-level localization results. The bug report provides failure symptoms and contextual clues, while the file-level ranking offers prior knowledge about the likelihood of each file containing the faulty implementation. 
To balance localization precision and computational cost, \toolname{} adopts a proportion-based candidate allocation strategy guided by file suspiciousness. Specifically, it assigns 60\% of method candidates from the top-ranked three files, 30\% from files ranked fourth and fifth, and the remaining 10\% from lower-ranked files. 
If higher-ranked files provide insufficient candidates, additional methods are selected from subsequent files.

After filtering, \toolname{} performs final method-level ranking by integrating the contrastive reasoning results described in Section~\ref{ref:reasoning}. Similar to file-level localization, the ranking prompt adopts a CoT reasoning strategy but is tailored toward fine-grained method semantics. The LLM first analyzes the bug report, inferred root cause, and method summaries. It then evaluates whether each method's functionality aligns with the identified failure mechanism and estimates its likelihood of being the faulty implementation. Finally, \toolname{} outputs the Top-$k$ suspicious methods as the final localization results.
By progressively combining structural characteristics, functional semantics, and contrastive root-cause evidence, \toolname{} connects high-level failure behaviors with concrete kernel implementations. 
The resulting method-level localization provides precise and interpretable fault locations, while also generating structured evidence for downstream repair.

\subsection{Fault Repair Knowledge Base Construction}
\label{sec:repair}
While fault localization determines where a kernel bug resides, automated repair further requires knowledge about what repair strategy should be applied and how that strategy can be realized in the target code. These two objectives require complementary knowledge. Historical repair cases can reveal how similar failures were resolved, but rarely provide directly reusable implementations. Conversely, historical code changes can provide concrete implementation patterns but may correspond to different failure mechanisms. To capture both perspectives, \toolname{} constructs two offline knowledge bases: a case-level semantic knowledge base for repair-direction knowledge and an implementation-pattern syntactic knowledge base for implementation guidance.

\textbf{I. Case-Level Semantic Knowledge Base}.
This knowledge base captures repair directions from historical repair cases. 
Rather than indexing isolated patches or commit messages, each knowledge case preserves a complete repair event, connecting the observed failure and triggering behavior with the developer's eventual repair.
Specifically, each case contains the crash report, reproducing testcase, developer commit message, fixing patch, and commit timestamp.
These artifacts provide complementary repair evidence. The crash report characterizes failure symptoms and execution paths, the test case captures the triggering behavior, and the commit message and patch record the developer's repair decision and implementation. 
We construct the knowledge base from Linux mainline history beginning with v4.13~\cite{linuxv413} by aligning fixing commits with crash reports and their corresponding reproducing test cases. 
After removing incomplete or inconsistent records, we obtain 2,510 historical repair cases. 

To support retrieval, \toolname{} represents each case from both semantic and lexical perspectives.
For semantic representation, the crash report is decomposed into the failure description, call trace, and execution metadata, which capture complementary aspects of the failure. These fields and the developer commit message are separately encoded using BGE-M3~\cite{chen2024bge}, preserving both failure-side and repair-side semantics.
\toolname{} additionally builds a kernel-aware BM25 index~\cite{robertson2009probabilistic} over the crash report and reproducing test case to retain exact kernel-specific signals that semantic embeddings may weaken. 
Volatile values, such as raw addresses and concrete resource identifiers, are normalized or removed, while informative elements, such as failure descriptions, stack symbols, file paths, kernel identifiers, and syscall names, are preserved. 
The original report, test case, commit message, and patch are retained as repair evidence and returned with each retrieved case.

\textbf{II. Implementation-Pattern Syntactic Knowledge Base}. 
The case-level knowledge base provides evidence about what repair direction may resolve a failure, but does not determine how that direction should be implemented in the localized kernel code.
\toolname{} therefore constructs an implementation-pattern syntactic knowledge base that captures reusable code transformations from historical kernel fixes.
Each pattern contains the commit message, patch, modified location, buggy and fixed code fragments, and commit timestamp. 
The buggy/fixed pair captures the concrete transformation performed by the developer, while the commit message and modified location provide its rationale and kernel context.
We extract repair patterns from Linux mainline history beginning with v4.13 and apply a four-stage filtering process to retain compact and transferable fixes. Specifically, \toolname{} filters patterns according to modification granularity, repair intent, syntactic characteristics, and subsystem coverage. 
This process removes large refactorings, maintenance-only changes, declaration-dominated edits, and overly hardware-specific modifications while retaining logic-bearing repairs involving, for example, control flow, resource management, synchronization, and error handling. 
After filtering, the knowledge base contains 21,132 repair patterns.

Each repair pattern is represented from two complementary perspectives: repair intent and code structure.
Because raw commit messages may describe failure symptoms without explicitly capturing the actual modification, \toolname{} uses an LLM to jointly analyze the commit message, patch, modified location, and buggy/fixed fragments. It summarizes each pattern using five repair-intent attributes: Context, Operation, Entity, Location, and Goal. The resulting representation is encoded using BGE-M3 as the repair-intent representation.
To capture implementation structure, \toolname{} parses the buggy code fragment using Tree-sitter and retains its abstract syntax tree (AST). 
We use the buggy side because the target code is likewise unrepaired when the knowledge base is queried, enabling direct structural comparison with historical pre-repair implementations. 
The corresponding fixed fragment and patch are retained as implementation references.

\subsection{Agent-Based Repair Pipeline}
\label{sec:repair-pipeline}

Building upon the fault localization results and the two repair knowledge bases, \toolname{} performs Linux kernel repair through a \textbf{Planner--Generator--Reviewer--Analyst} pipeline. 
Rather than treating repair as a one-shot patch generation task, \toolname{} 
formulates it as an iterative process in which repair hypotheses are progressively constructed, implemented, validated, and refined. Given a crash report, reproducing test case, target kernel revision and configuration, and the Top-$k$ suspicious functions and root-cause explanation produced by fault localization, the pipeline progressively transforms localization evidence into a validation-passing patch.

The four agents serve as role-specialized stages of a unified workflow: the Planner constructs repair hypotheses by combining localization results with historical repair cases; the Generator translates each hypothesis into candidate patches using target-code context and historical implementation patterns; the Reviewer selects promising candidates for executable validation; and the Analyst interprets validation feedback to guide subsequent repair attempts.

\textbf{I. Planner: Repair Hypothesis Construction.} The Planner determines what repair hypothesis should be explored. Although fault localization provides a ranked list of suspicious functions and a root-cause explanation, these results do not directly specify which functions should be modified or what repair strategy should be applied. 
The Planner therefore augments localization evidence with historical repair cases to construct a small set of evidence-supported repair hypotheses.

\textit{Semantic Case Retrieval.} The Planner queries the case-level semantic knowledge base using the current crash report, reproducing test case, and inferred root cause. To prevent future-information leakage, only historical cases committed before the target bug are eligible for retrieval.
Retrieval combines semantic, lexical, and behavioral evidence. 
The semantic similarity score is computed:
\[
S_{\mathrm{sem}}
= 0.3 \cdot \mathrm{sim}_{\mathrm{desc}}
+ 0.3 \cdot \mathrm{sim}_{\mathrm{trace}}
+ 0.4 \cdot \mathrm{sim}_{\mathrm{root}},
\]
where $\mathrm{sim}_{\mathrm{desc}}$ and $\mathrm{sim}_{\mathrm{trace}}$ measure cosine similarity between the target and historical failure descriptions and traces, respectively, while $\mathrm{sim}_{\mathrm{root}}$ measures similarity between the inferred root cause and historical commit messages. 
Root-cause similarity receives the largest weight because it captures the underlying failure mechanism, while descriptions and traces provide complementary symptom- and execution-level evidence.
In parallel, \toolname{} applies kernel-aware BM25 retrieval to normalized crash reports and reproducing test cases, preserving exact matches of kernel identifiers, stack symbols, APIs, and syscalls that dense representations may overlook. We retain the Top-100 candidates from each retriever and fuse their rankings using reciprocal rank fusion (RRF) with $k=60$. These settings follow established retrieval practices and balance candidate coverage with reranking cost~\cite{tang2024found,hu2023revisiting,xin2019sharpfix,cormack2009reciprocal}. 
The resulting relevance score, $S_{\mathrm{rel}}$, captures complementary semantic and lexical evidence.

To further distinguish cases with similar failure behavior, we compute a behavioral similarity score:
\[
S_{\mathrm{beh}}
= 0.6 \cdot \mathrm{score}_{\mathrm{trace}}
+ 0.3 \cdot \mathrm{score}_{\mathrm{tc}}
+ 0.1 \cdot \mathrm{score}_{\mathrm{meta}},
\]
where $\mathrm{score}_{\mathrm{trace}}$ measures position-sensitive similarity between call-trace function sequences, $\mathrm{score}_{\mathrm{tc}}$ measures similarity between syscall sequences in reproducing test cases, and $\mathrm{score}_{\mathrm{meta}}$ captures execution-environment consistency. Call-trace similarity receives the largest weight because it more directly reflects the observed failure path.
After normalizing the relevance and behavioral scores to a common scale, we compute the final case score:
\[
S_{\mathrm{case}}
= 0.8 \cdot S_{\mathrm{rel}}
+ 0.2 \cdot S_{\mathrm{beh}}.
\]
This weighting prioritizes semantic and lexical relevance while using behavioral evidence to refine the ranking. The highest-ranked cases, together with their crash reports, test cases, commit messages, and fixing patches, are provided to the Planner as historical repair evidence.

\textit{Repair Hypothesis Construction.} The Planner jointly reasons over the Top-$k$ localized functions, inferred root cause, and retrieved historical cases to construct repair hypotheses. Each hypothesis specifies a candidate repair scope, a refined explanation of the failure mechanism, a high-level repair strategy, and the evidence supporting that strategy.
The Planner initially prioritizes highly ranked suspicious functions to keep the repair scope focused. However, some kernel bugs require coordinated modifications across multiple functions or files. The Planner therefore expands the repair scope only when explicit evidence indicates a functional dependency, such as resource acquisition and release, initialization and cleanup, synchronization, callback lifecycle, or caller–callee error propagation. This localization-guided strategy avoids unrestricted repository exploration while retaining the ability to capture multi-location repairs.

The Planner also consults shared repair memory containing previously attempted scopes and their failure summaries. Previously unsuccessful combinations are treated as negative evidence and excluded or deprioritized in subsequent planning. The resulting hypotheses are forwarded to the Generator for concrete patch synthesis.

\textbf{II. Generator: Context-Grounded Patch Generation.}
The Generator determines how a selected repair hypothesis should be implemented in the target kernel. 
A high-level repair direction alone is insufficient because a valid kernel patch must conform to local APIs, control flow, resource-management conventions, and synchronization requirements. 
The Generator therefore combines the Planner's repair hypothesis with target-code context and historical implementation patterns.

\textit{Target-Context Construction.}
For each selected repair scope, the Generator first collects focused implementation context around the target functions, including their bodies, surrounding declarations and macros, relevant data structures, related functions, and involved kernel APIs. 
For hypotheses involving multiple locations, the context is extended to the corresponding lifecycle or dependency relationships, such as initialization/cleanup pairs or resource-management paths. 
This focused context provides sufficient implementation evidence without exposing the LLM to unnecessary repository-scale code.

\textit{Implementation-Pattern Retrieval.} 
The Generator retrieves historical code transformations from the implementation-pattern syntactic knowledge base to identify concrete implementations of the proposed repair strategy. 
Following the knowledge-base representation, the repair hypothesis and target context are summarized using five repair-intent attributes: Context, Operation, Entity, Location, and Goal. These attributes are encoded using BGE-M3, and candidate patterns are ranked by cosine similarity. 
We retain the Top-100 candidates for structural reranking, allowing semantically relevant transformations to be considered before applying more selective compatibility criteria.

However, similar repair intent does not guarantee implementation compatibility. We therefore assess structural similarity between the target buggy code and the buggy-side fragment of each historical pattern. 
Both are parsed using Tree-sitter, preserving control-flow constructs, declarations, expressions, return statements, and function-call structures. To reduce sensitivity to superficial differences, ordinary identifiers and literals are normalized into generic variable and constant nodes, respectively, while function-call names are retained to preserve API-level information.
We calculate AST similarity using normalized tree edit distance~\cite{zhang1989simple} and combine it with subsystem and API compatibility:
\[
S_{\mathrm{struct}}(q,p)
=
\left(0.2+0.8S_{\mathrm{AST}}(q,p)\right)
\cdot M_{\mathrm{sub}}(q,p)
\cdot M_{\mathrm{API}}(q,p),
\]
where $\mathrm{S}_{\mathrm{AST}}(q,p)$ measures structural similarity between the target code (q) and historical pattern (p). 
The subsystem factor $\mathrm{M}_{\mathrm{sub}}(q,p)$ equals 1.5 when both belong to the same subsystem and 1.0 otherwise. 
Similarly, the API factor $\mathrm{M}_{\mathrm{API}}(q,p)$ equals 1.2 when they share a relevant core API and 1.0 otherwise. 
The base term preserves candidates with limited structural similarity, while the multiplicative factors prioritize transformations compatible with the target subsystem and APIs.
Finally, we fuse the repair-intent and structural rankings using RRF (k=60) and select the Top-3 patterns. Each pattern provides the historical buggy code, corresponding developer modification, and subsystem/API context, offering concrete implementation evidence for patch generation.
Given the repair hypothesis, target-code context, and retrieved implementation patterns, the Generator finally synthesizes candidate patches that adapt historical transformations to the target kernel implementation.

\textbf{III. Reviewer: Candidate Screening and Validation.}
The Reviewer determines which candidate should undergo executable kernel validation. 
This stage is necessary because kernel validation is substantially more expensive than patch generation: each candidate may require patch application, compilation, kernel image construction, booting, and reproducer execution. 
The Reviewer therefore serves as a lightweight gate that filters implausible candidates before they consume the validation budget.

Given the current repair hypothesis and generated candidates, the Reviewer evaluates whether each patch directly addresses the inferred root cause, completely covers the intended repair scope, and introduces only necessary modifications. It further examines compatibility with the surrounding kernel implementation, including API usage, resource lifetime, synchronization, and error-handling logic. Candidates that merely suppress the observed symptom, omit necessary coordinated modifications, or introduce unrelated changes are rejected.
If no candidate is sufficiently plausible, control returns to the Generator for another generation attempt without consuming the sandbox-validation budget. Otherwise, the Reviewer selects the most promising candidate and dispatches it to the sandbox validator.

Validation proceeds progressively to reject invalid patches as early as possible. The validator first applies the patch to the target kernel revision and compiles the affected code. If compilation succeeds, it builds the kernel image and boots the patched kernel in QEMU. Finally, the original reproducing test case is executed against the patched kernel. Validation terminates immediately when an earlier stage fails, avoiding unnecessary downstream execution. A patch that successfully passes all stages is returned as a validation-passing patch; otherwise, the failed stage and corresponding diagnostic information are forwarded to the Analyst.

\textbf{IV. Analyst: Validation-Guided Repair Refinement.}
The Analyst determines how to respond to validation failures by distinguishing implementation errors from flawed repair hypotheses. 
Compilation failures typically indicate implementation issues, whereas patches that compile and execute but fail to resolve the original crash suggest that the repair hypothesis may be incomplete or incorrect.

Based on the selected patch, current hypothesis, failed validation stage, diagnostic logs, and previous attempts, the Analyst selects one of three actions: (I) \textbf{Implementation refinement} retains the current repair scope and hypothesis but provides concrete feedback to the Generator about how the patch should be corrected. This action is typically used for patch-application errors, compilation failures, or local implementation inconsistencies.
(II) \textbf{Hypothesis revision} retains the current repair scope but revises the explanation or repair strategy when the generated implementation is valid yet fails to eliminate the target failure. The revised hypothesis is then used to refresh the relevant repair evidence and guide another generation attempt.
(III) \textbf{Scope abandonment} is triggered when repeated attempts provide sufficient evidence that the current function set is unlikely to contain a viable repair. The failed scope and its summarized evidence are recorded in shared repair memory, and control returns to the Planner to construct a new hypothesis from the remaining localization candidates.
Through this closed-loop process, \toolname{} integrates fault localization, historical repair knowledge, patch generation, and executable validation into an end-to-end Linux kernel repair workflow.

\section{Experimental Setup}
\label{sec:evaluation}
In this section, we introduce our experimental setup, including the research questions addressed, the studied datasets, the baselines, the evaluation metrics, and the implementation details.

\subsection{Research Questions}

To assess the performance of \toolname{}, we address the following four research questions (RQs):
\begin{itemize}[leftmargin=0.4cm]
    \item \textbf{RQ1} How effective is \toolname{} in localizing Linux kernel faults?
    \item \textbf{RQ2} How effective is \toolname{} in repairing Linux kernel faults?
    \item \textbf{RQ3} How is fault localization quality associated with repair effectiveness of \toolname?
    \item \textbf{RQ4} What are the contributions of the major components of \toolname{}?
\end{itemize}

\subsection{Evaluation Datasets}

\newcommand{\kgym}{KGYM}

\newcommand{\dataall}{$\mathit{D}^{all}$}
\newcommand{\datagoodm}{$\mathit{D}_{M}^{\mathrm{MN}}$}
\newcommand{\databadm}{$\mathit{D}_{M}^{\mathrm{UN}}$}
\newcommand{\datagoodf}{$\mathit{D}_{F}^{\mathrm{MN}}$}
\newcommand{\databadf}{$\mathit{D}_{F}^{\mathrm{UN}}$}

We base our evaluation on an extended version of \kgym{}~\cite{mathai2024kgym}, a public Linux kernel fault localization dataset used in prior work~\cite{syzbot}. 
The original dataset comprises 279 Linux kernel bugs, each accompanied by a bug report, test case, fixing patch, and reproduction instructions.
We first attempted to reproduce all 279 bugs in our local environment. 
Because our experimental platform (Ubuntu 20.04 with QEMU 4.2.1) differs from the original Google Cloud environment, 88 bugs could be successfully reproduced.
To increase the size and representativeness of the evaluation dataset, we further followed the \kgym{} pipeline to collect 684 additional bugs from syzbot~\cite{syzbot}. 
Among them, 122 were successfully reproduced in our environment.
Combining the two sets results in 210 reproducible bugs used for our final evaluation.
Table~\ref{tab:dataset} summarizes the dataset, including the number of collected bugs (Total), successfully reproduced bugs (Repro), and the MN/UN distributions at the file and method levels.

Following \toololdname{} ~\cite{wang2026betterlinuxkernelfault}, we further categorize the reproduced bugs according to whether the bug report explicitly reveals ground-truth location information. At the file level, a case is classified as MN if the report contains the complete relative path of at least one ground-truth faulty file; otherwise, it is classified as UN. Merely mentioning a file name, a directory fragment, or a related path does not count as a file-level mention. 
At the method level, we analogously classify a case according to whether the report explicitly mentions a ground-truth faulty method. 
We denote the resulting subsets by \datagoodf{} and \databadf{} at the file level, and by \datagoodm{} and \databadm{} at the method level, where the superscript indicates the localization granularity and the subscript indicates whether the report explicitly mentions a ground-truth fault location.
The file-level partition contains 161 MN and 49 UN cases, while the corresponding method-level partition contains 111 MN and 99 UN cases. We use the file-level partition for file localization and the method-level partition for method localization and repair analyses.

\begin{table}[]
\caption{Overview of the evaluation datasets.}

\begin{tabular}{@{}c|cccc@{}}
\toprule
Source    & Total & Repro & $\mathit{D}_{F}^{\mathrm{MN}}/\mathit{D}_{F}^{\mathrm{UN}}$ & $\mathit{D}_{M}^{\mathrm{MN}}/\mathit{D}_{M}^{\mathrm{UN}}$ \\ \midrule
KGYM & 279   & 88           & 79/9                             & 50/38                              \\
syzbot        & 684   & 122          & 82/40                            & 61/61                              \\ \midrule
Summary       & 963   & 210          & 161/49                           & 111/99                             \\ \bottomrule
\end{tabular}
\label{tab:dataset}
\end{table}

\subsection{Baselines}
\label{sec:baselines}

To comprehensively evaluate both the fault localization and repair effectiveness of \toolname{}, we compare it against representative state-of-the-art techniques for the two tasks.

\textbf{Fault Localization Baselines.} We compare \toolname{} with three representative techniques: \linuxfl{}~\cite{zhou2025benchmarking}, \agentless{}~\cite{xia2024agentless}, and \textit{PathIdea}~\cite{chen2021pathidea}. \linuxfl{} is specifically designed for Linux kernel fault localization, whereas \agentless{} represents a state-of-the-art LLM-based approach for general-purpose software fault localization. \textit{PathIdea} is an information-retrieval-based method that ranks suspicious files from execution-path evidence and does not produce method-level candidates. 
We also include two representative traditional techniques: the crash-based \textit{CrashLocator}~\cite{wu2014crashlocator}, which analyzes crash stack traces, and the IR-based \textit{FineLocator}~\cite{zhang2019finelocator}, which performs method-level localization. The localization granularity follows each technique's original design: \textit{PathIdea} produces file-level rankings, whereas \textit{FineLocator} and \textit{CrashLocator} produce method-level rankings.
We exclude traditional spectrum- and mutation-based techniques, such as SBFL~\cite{zou2019empirical, wen2019historical} and MBFL~\cite{jia2010analysis, andrews2006using}, because they rely on execution information that is difficult to obtain reliably for kernel bugs.

\textbf{Fault Repair Baselines.} We compare \toolname{} against two representative LLM-based repair approaches, \textit{SWE-agent}~\cite{yang2024swe} and \agentless{}~\cite{xia2024agentless}. 
Our evaluation targets a realistic Linux kernel repair setting, where approaches must localize and repair faults directly from bug reports without access to ground-truth fault locations. \textit{SWE-agent} serves as the underlying agent framework of the \linuxfl{} localization baseline, while \agentless{} supports both localization and repair, enabling consistent comparisons across the two stages~\cite{zhou2025benchmarking,xia2024agentless}. 

We exclude \textit{RepairAgent}~\cite{bouzenia2025repairagent} because it targets Java programs and cannot be directly applied to the Linux kernel; adapting it would require replacing its localization mechanism or supplying ground-truth fault locations, which would depart from our evaluation setting. We also exclude the kernel-specific \textit{kAgent}~\cite{mathai2025crashfixer}, whose implementation is not publicly available and whose strongest reported configuration assumes the ground-truth faulty file. Finally, we exclude the concurrent \textit{PatchAdvisor}~\cite{bai2026patchadvisor}, which focuses on refining initial patches using multi-version patch histories and evaluates end-to-end repair on a restricted subset of bugs with multiple LKML patch revisions, rather than the general localization-to-repair setting considered in this study.

\subsection{Metrics}
\label{sec:metrics}
To evaluate fault localization and repair effectiveness, we use five metrics that are commonly adopted in existing studies.

\begin{itemize}[leftmargin=0.4cm]
    \item \textbf{(Localization) Top@$k$}~\cite{wang2026betterlinuxkernelfault,zou2019empirical,li2019deepfl}: The ratio of kernel bugs whose faulty file/method appears in the top-$k$ ranked candidates (for $k = 1, 3, 5, 10$).
    \item \textbf{(Localization) Mean Reciprocal Rank (MRR)}~\cite{voorhees1999trec}: The average reciprocal rank of the ground-truth faulty file/method across all kernel bugs, where higher values indicate better ranking performance.
    \item \textbf{(Localization) Mean First Rank (MFR)}~\cite{li2021fault}: Given the best rank of the faulty file/method (if involving multiple ones) for a kernel bug, MFR is the average value of the best ranks across all faulty files/methods.
    \item \textbf{(Repair) Repair Rate}~\cite{mathai2025crashfixer,mu2026experepair}: The proportion of evaluated bugs for which an approach generates a patch that passes executable validation.
    \item \textbf{(Repair) Patch Correctness}~\cite{wang2019machinepatches,ye2021quixbugs}: The proportion of evaluated bugs for which an approach generates a validation-passing patch that semantically resolves the underlying fault.
\end{itemize}

For \textit{patch correctness}, two authors with over three years of Linux kernel development experience independently assessed a stratified sample of 30 cases. They achieved almost perfect inter-rater agreement (Cohen's $\kappa = 0.861$)~\cite{cohen1960coefficient}. 
After resolving disagreements through discussion, the evaluation continued with the remaining patches.


\subsection{Implementation and Configuration}

To ensure a fair comparison, we use \texttt{DeepSeek-V3.2} as the underlying LLM for both \toolname{} and all LLM-based baselines.
For fault localization, we set the sampling temperature to $0$ and retain the Top-$k$ candidates ($K=10$) for both file- and function-level localization. By default, each contrastive set consists of the original failing test case and three passing mutants. 
For syntax-aware filtering, we follow the training configuration of \toololdname{}~\cite{wang2026betterlinuxkernelfault}. Specifically, the multi-task MLP takes 10 normalized structural features as input and is trained on 1,000 syzbot defects excluded from the evaluation set for 200 epochs using Adam with a learning rate of $10^{-3}$. 
We discard the bottom 20\% of function candidates ranked by the MLP. For semantic filtering, we adopt a 16K-token context budget, accommodating summaries of approximately 80 functions per bug. 
To prioritize functions in highly ranked files while maintaining broader coverage, we allocate 60\%, 30\%, and 10\% of the summary slots to files ranked 1--3, 4--5, and below 5, respectively.

For knowledge-base implementation, we construct both knowledge bases offline. For the case-level semantic knowledge base, we precompute embeddings using BGE-M3 and store them in SQLite alongside the corresponding repair records. 
We additionally construct a BM25 index over normalized crash reports and reproducing test cases, linking each indexed entry to its repair record via the syzbot case ID. For the implementation-pattern syntactic knowledge base, we encode each five-attribute repair intent using BGE-M3 and store its embedding together with the commit timestamp, modified location, and corresponding patch. During retrieval, we reuse the precomputed embeddings for semantic matching and employ Tree-sitter to parse the buggy-side code fragments of shortlisted patterns for structural reranking.

For fault repair, we implement the multi-agent repair workflow using LangGraph, maintaining an independent thread state for each repair hypothesis to track the current patch and diagnostics from previous validation failures. 
In each repair round, the Generator produces three candidate patches using sampling temperatures of $0$, $0.3$, and $0.5$, respectively, to promote patch diversity. 
All other LLM calls use a sampling temperature of $0$. 
The validation sandbox employs three parallel workers with isolated workspaces. Each worker validates candidate patches against the target kernel revision and case-specific kernel configuration, using 20 parallel build jobs and a QEMU virtual machine with 4~GB of memory.


\section{Results}

\subsection{RQ1: How effective is \toolname{} in localizing Linux kernel faults?}
\label{sec:RQ1}

\textbf{Analysis.}
To answer RQ1, we evaluate the fault localization effectiveness of \toolname{} at both file and method levels against five representative baselines: \linuxfl{}, \agentless{}, \textit{PathIdea}, \textit{FineLocator}, and \textit{CrashLocator}.
We use standard ranking-based metrics, including Top@k (k = 1, 3, 5, 10), MRR, and MFR. 
To examine the influence of explicit fault-location hints in bug reports, we further evaluate all approaches on the complete dataset (\dataall{}) and the subsets where the ground-truth faulty files or methods are mentioned (MN) or unmentioned (UN).

\begin{table}[t]
\centering
\caption{File-level fault localization effectiveness (RQ1).}
\label{tab:rq1-file-localization}
\resizebox{.7\columnwidth}{!}{
\begin{tabular}{@{}llrrrrrr@{}}
\toprule
Data & Method & Top@$1$ & Top@$3$ & Top@$5$ & Top@$10$ & MRR & MFR \\
\midrule
\multirow{4}{*}{\dataall{}}
& \toolname{} & \textbf{56.19\%} & \textbf{79.05\%} & \textbf{82.86\%} & \textbf{89.05\%} & \textbf{0.68} & \textbf{2.94} \\
& \agentless{} & 53.81\% & 71.42\% & 76.67\% & 83.33\% & 0.64 & 3.46 \\
& \linuxfl{} & 43.81\% & 63.81\% & 70.95\% & 73.33\% & 0.50 & 4.23 \\
& \textit{PathIdea} & 6.67\% & 13.33\% & 15.71\% & 34.76\% & 0.11 & 8.06 \\
\midrule
\multirow{4}{*}{\datagoodf{}}
& \toolname{} & \textbf{69.57\%} & \textbf{93.79\%} & \textbf{97.52\%} & \textbf{98.14\%} & \textbf{0.82} & \textbf{1.65} \\
& \agentless{} & 68.32\% & 89.44\% & 95.65\% & 98.14\% & 0.80 & 1.79 \\
& \linuxfl{} & 55.56\% & 77.78\% & 84.57\% & 85.80\% & 0.67 & 2.98 \\
& \textit{PathIdea} & 8.70\% & 15.53\% & 18.63\% & 42.23\% & 0.14 & 7.93 \\
\midrule
\multirow{4}{*}{\databadf{}}
& \toolname{} & \textbf{12.24\%} & \textbf{30.61\%} & \textbf{34.69\%} & \textbf{59.18\%} & \textbf{0.22} & \textbf{7.18} \\
& \agentless{} & 6.12\% & 12.24\% & 14.29\% & 34.69\% & 0.13 & 8.96 \\
& \linuxfl{} & 6.12\% & 18.36\% & 26.53\% & 32.65\% & 0.15 & 8.53 \\
& \textit{PathIdea} & 0.00\% & 6.12\% & 6.12\% & 10.20\% & 0.03 & 10.41 \\
\bottomrule
\end{tabular}}
\end{table}

\smallskip
\noindent
\textbf{Results.}
Tables~\ref{tab:rq1-file-localization} and~\ref{tab:rq1-localization} present the file- and method-level localization results, respectively. 
Note that \textit{FineLocator} and \textit{CrashLocator} perform poorly, with method-level 
Top@$5$ accuracies of 0\% and 0.85\%, respectively; thus we omit them from further analysis.
Overall, \toolname{} consistently achieves the best performance across both localization levels. 
At the file level, \toolname{} achieves a Top@1 accuracy of 56.19\%, outperforming \agentless{} (53.81\%), \linuxfl{} (43.81\%),  and \irfl~ (6.67\%). 
Its advantage becomes more pronounced at the method level, where it achieves 36.67\% Top@1 accuracy, exceeding the strongest baseline, \linuxfl{} (29.05\%), by 7.62 percentage points. 
Similar improvements are observed across other Top@k metrics, with \toolname{} achieving the highest MRR and lowest MFR at both levels.

\begin{table}[]
\centering
\caption{Method-level fault localization effectiveness (RQ1).}
\label{tab:rq1-localization}
\resizebox{.7\columnwidth}{!}{
\begin{tabular}{@{}llrrrrrr@{}}
\toprule
Data & Method & Top@$1$ & Top@$3$ & Top@$5$ & Top@$10$ & MRR & MFR \\
\midrule
\multirow{3}{*}{\dataall{}}
& \toolname{} & \textbf{36.67\%} & \textbf{53.33\%} & \textbf{60.00\%} & \textbf{66.67\%} & \textbf{0.47} & \textbf{5.22} \\
& \agentless{} & 23.81\% & 39.05\% & 43.81\% & 54.29\% & 0.32 & 6.78 \\
& \linuxfl{} & 29.05\% & 44.29\% & 48.10\% & 53.81\% & 0.36 & 6.30 \\
\midrule
\multirow{3}{*}{\datagoodm{}}
& \toolname{} & \textbf{62.16\%} & \textbf{82.88\%} & \textbf{90.09\%} & \textbf{93.69\%} & \textbf{0.74} & \textbf{2.37} \\
& \agentless{} & 44.14\% & 65.77\% & 72.07\% & 88.29\% & 0.56 & 3.93 \\
& \linuxfl{} & 52.25\% & 79.28\% & 81.98\% & 84.68\% & 0.63 & 3.14 \\
\midrule
\multirow{3}{*}{\databadm{}}
& \toolname{} & \textbf{8.08\%} & \textbf{20.20\%} & \textbf{26.26\%} & \textbf{36.36\%} & \textbf{0.16} & \textbf{8.41} \\
& \agentless{} & 1.01\% & 9.09\% & 12.12\% & 16.16\% & 0.06 & 9.97 \\
& \linuxfl{} & 3.03\% & 5.05\% & 10.10\% & 19.19\% & 0.06 & 9.84 \\
\bottomrule
\end{tabular}}
\end{table}

The performance differences are particularly evident when bug reports do not explicitly reveal the faulty locations.
On the file-level UN subset (\databadf{}), \toolname{} achieves 12.24\% Top@1 and 59.18\% Top@10, compared with 6.12\% and 34.69\% for \agentless{}, respectively. 
At the method level, \toolname{} achieves 8.08\% Top@1 and 36.36\% Top@10 on the UN subset (\databadm{}), substantially outperforming the strongest baseline results of 3.03\% and 19.19\%, respectively. 
These improvements suggest that the contrastive reasoning and hierarchical context analysis employed by \toolname{} help identify fault-relevant locations even when explicit localization hints are unavailable.

On the MN subsets (\datagoodf{} and \datagoodm{}), all approaches generally achieve higher localization accuracy, highlighting the strong association between explicit fault-location information and localization effectiveness. Nevertheless, \toolname{} maintains its advantage, achieving 69.57\% file-level and 62.16\% method-level Top@1 accuracy, compared with the strongest baseline results of 68.32\% and 52.25\%, respectively. 
Notably, the improvement is more pronounced at the method level, suggesting that \toolname{} is particularly effective at narrowing suspicious files down to faulty methods.
Overall, these results demonstrate that \toolname{} provides more accurate fault localization than existing kernel-specific and general-purpose LLM-based approaches, particularly for challenging faults without explicit location hints. Its stronger method-level localization also provides a more focused starting point for the subsequent automated repair process.

The ranking differences among \toolname{}, \agentless{}, and \linuxfl{} are statistically significant at both the file level ($\chi^2 = 18.25$, $p < 0.001$) and the method level ($\chi^2 = 49.56$, $p < 0.001$), as indicated by Friedman tests~\cite{demšar2006statistical}.
Post hoc Wilcoxon signed-rank tests~\cite{wilcoxon1945individual} show that \toolname{} outperforms \agentless{} at the file level ($W = 603$, $p < 0.001$) and the method level ($W = 907$, $p < 0.001$).
It also outperforms \linuxfl{} at the file level ($W = 786$, $p = 0.003$) and the method level ($W = 1281$, $p < 0.001$). 

\finding{RQ1}{
\toolname{} consistently outperforms state-of-the-art baselines in both file- and method-level fault localization, with particularly pronounced improvements for faults without explicit location hints. 
These results demonstrate its effectiveness in identifying fault-relevant code and providing precise localization evidence for downstream automated repair.
}

\subsection{RQ2: How effective is \toolname{} in repairing Linux kernel faults?}
\label{sec:RQ2}
\textbf{Analysis.}
To answer RQ2, we evaluate the end-to-end repair effectiveness of \toolname{} against \textit{SWE-agent} and \agentless{} on 210 reproducible Linux kernel bugs. All approaches operate without ground-truth fault locations and are evaluated using the same kernel-specific validation pipeline. 
We measure repair rate, the proportion of bugs for which a generated patch passes executable validation, and patch correctness, the proportion of bugs for which a generated patch is further judged semantically correct. 
We report both metrics over the complete dataset and separately for bugs whose faulty methods are mentioned (MN) or unmentioned (UN) in their crash reports. We further examine the repair effectiveness of \toolname~across bug subtypes.
Following existing work~\cite{tan2014bug}, we classify all bugs in the dataset into three categories: concurrency bugs (e.g., deadlocks), semantic bugs (e.g., exception handling), and memory bugs (e.g., null-pointer dereference). 

\begin{table}[]
\centering
\caption{End-to-end fault repair effectiveness (RQ2).}
\label{tab:rq2-end2end}
\resizebox{.6\columnwidth}{!}{
\begin{tabular}{@{}llcc@{}}
\toprule
Data & Method & Repair Rate & Patch Correctness \\
\midrule
\multirow{3}{*}{\dataall{}}
& \toolname{} & \textbf{144/210 (68.57\%)} & \textbf{71/210 (33.81\%)} \\
& \agentless{} & 81/210 (38.57\%) & 26/210 (12.38\%) \\
& \textit{SWE-agent} & 59/210 (28.10\%) & 29/210 (13.81\%) \\
\midrule
\multirow{3}{*}{\datagoodm{}}
& \toolname{} & \textbf{83/111 (74.77\%)} & \textbf{49/111 (44.14\%)} \\
& \agentless{} & 51/111 (45.95\%) & 18/111 (16.22\%) \\
& \textit{SWE-agent} & 33/111 (29.73\%) & 20/111 (18.02\%) \\
\midrule
\multirow{3}{*}{\databadm{}}
& \toolname{} & \textbf{61/99 (61.62\%)} & \textbf{22/99 (22.22\%)} \\
& \agentless{} & 30/99 (30.30\%) & 8/99 (8.08\%) \\
& \textit{SWE-agent} & 26/99 (26.26\%) & 9/99 (9.09\%) \\
\bottomrule
\end{tabular}}
\end{table}

\smallskip
\noindent
\textbf{Results.}
Tables~4 and~5 present the repair results, from which we make the following observations.
\toolname~substantially outperforms existing approaches in end-to-end Linux kernel repair. As shown in Table~4, \toolname~successfully repairs 144 of the 210 bugs (68.57\%), substantially outperforming \agentless~(38.57\%) and \textit{SWE-agent} (28.10\%) by 30.00 and 40.47 percentage points, respectively. 
More importantly, \toolname{} produces 71 semantically correct patches (33.81\%), compared with 26 (12.38\%) for \agentless{} and 29 (13.81\%) for \textit{SWE-agent}. 
This represents a 144.83\% relative improvement over the strongest baseline, \textit{SWE-agent}, in patch correctness.

\toolname~maintains its advantage even when crash reports provide no explicit faulty-method hints. 
On the MN subset (\datagoodm{}), \toolname~achieves a repair rate of 74.77\% and patch correctness of 44.14\%, outperforming both baselines. 
More notably, on the more challenging UN subset (\databadm{}), it achieves 61.62\% and 22.22\%, respectively, compared with 30.30\% and 8.08\% for \agentless~and 26.26\% and 9.09\% for \textit{SWE-agent}. 
Although the absence of location hints reduces repair effectiveness, \toolname~retains a substantial advantage, suggesting that its localization-guided repair process is less dependent on explicit fault locations in crash reports.

The differences in repair effectiveness among \toolname{}, \agentless{}, and
\textit{SWE-agent} are statistically significant for both repair rate
($Q(2) = 106.16$, $p < 0.001$) and patch correctness ($Q(2) = 57.55$,
$p < 0.001$), as indicated by Cochran's $Q$ tests~\cite{cochran1950comparison}.
Post hoc exact McNemar tests~\cite{mcnemar1947note}, with Holm correction for
the pairwise comparisons~\cite{holm1979simple}, show that \toolname{} outperforms
\agentless{} on repair rate ($p_{\mathrm{Holm}} = 2.46\times10^{-13}$) and patch
correctness ($p_{\mathrm{Holm}} = 2.72\times10^{-9}$).
It also outperforms \textit{SWE-agent} on repair rate
($p_{\mathrm{Holm}} = 2.67\times10^{-20}$) and patch correctness
($p_{\mathrm{Holm}} = 3.26\times10^{-9}$).

\begin{table}[]
\centering
\caption{Repair performance across fine-grained bug subtypes (RQ2).}
\label{tab:rq2-bugtypes}
\resizebox{\columnwidth}{!}{
\begin{tabular}{llrrr}
\toprule
Category & Subtype & Cases & Repair Rate & Patch Correctness \\
\midrule
Memory & Overflow & 39 & 32 (82.05\%) & 20/39 (51.28\%) \\
Memory & NULL Pointer Dereference & 27 & 14 (51.85\%) & 10/27 (37.04\%) \\
Memory & Dangling Pointer & 24 & 14 (58.33\%) & 8/24 (33.33\%) \\
Memory & Memory Leak & 15 & 9 (60.00\%) & 5/15 (33.33\%) \\
Memory & Other & 8 & 6 (75.00\%) & 2/8 (25.00\%) \\
Memory & Double Free & 2 & 1 (50.00\%) & 0/2 (0.00\%) \\
Memory & Uninitialized Memory Read & 2 & 0 (0.00\%) & 0/2 (0.00\%) \\
Semantic & Missing Cases & 23 & 14 (60.87\%) & 5/23 (21.74\%) \\
Semantic & Wrong Control Flow & 19 & 13 (68.42\%) & 7/19 (36.84\%) \\
Semantic & Corner Cases & 11 & 7 (63.64\%) & 3/11 (27.27\%) \\
Semantic & Wrong Functionality Implementation & 6 & 6 (100.00\%) & 0/6 (0.00\%) \\
Semantic & Exception Handling & 3 & 3 (100.00\%) & 1/3 (33.33\%) \\
Semantic & Typo & 2 & 2 (100.00\%) & 2/2 (100.00\%) \\
Semantic & Missing Features & 1 & 0 (0.00\%) & 0/1 (0.00\%) \\
Semantic & Other Wrong Functionality Implementation & 1 & 0 (0.00\%) & 0/1 (0.00\%) \\
Concurrency & Deadlock & 14 & 12 (85.71\%) & 4/14 (28.57\%) \\
Concurrency & Data Race & 11 & 9 (81.82\%) & 3/11 (27.27\%) \\
Concurrency & Other & 2 & 2 (100.00\%) & 1/2 (50.00\%) \\
\bottomrule
\end{tabular}}
\end{table}

Repair effectiveness varies considerably across bug types, revealing a substantial gap between executable validation and semantic correctness. 
As shown in Table~5, \toolname~performs particularly well on memory overflows, achieving a repair rate of 82.05\% (32/39) and patch correctness of 51.28\% (20/39). 
It also achieves high repair rates for concurrency bugs, including deadlocks (85.71\%) and data races (81.82\%). However, their patch correctness remains relatively low, at 28.57\% and 27.27\%, respectively. 
A similar discrepancy appears for wrong functionality implementation, where all six bugs yield validation-passing patches, but none is judged semantically correct. 
These findings indicate that passing executable validation does not necessarily imply that a patch correctly addresses the underlying fault, particularly for bugs involving complex program semantics or concurrent behavior.

\finding{RQ2}{
\toolname{} achieves a repair rate of 68.57\%, outperforming \agentless{} and \textit{SWE-agent} by 30.00\% and 40.47\%, respectively. 
It also produces 71 semantically correct repairs (33.81\%), achieving a 2.45× improvement over the strongest baseline. 
These advantages persist even when crash reports lack explicit faulty-method hints.
}

\subsection{RQ3: How is fault localization quality associated with repair effectiveness of \toolname?}
\label{sec:RQ3}

\textbf{Analysis.}
To answer RQ3, we investigate the relationship between fault localization accuracy and downstream repair effectiveness.
We group the 210 bugs according to whether the ground-truth faulty function appears within the Top-1, Top-3, Top-5, or Top-10 localization results of \toolname{}. 
These groups are cumulative, allowing us to examine repair effectiveness under different localization coverage conditions.
We additionally examine bugs whose faulty functions fall outside the Top-10 results. For each group, we report repair rate and patch correctness.

\smallskip
\noindent
\textbf{Results.}
Table~\ref{tab:rq3-coverage} presents the results related to the relationship between the localization conditions and their downstream repair effectiveness. 
First, it shows that accurate fault localization is strongly associated with higher repair effectiveness. When the ground-truth faulty function appears within the Top-10 localization results, \toolname{} achieves a repair rate of 78.57\% (110/140), compared with 48.57\% (34/70) when the faulty function is missed. More notably, patch correctness increases from 4.29\% to 48.57\%, a difference of 44.29 percentage points. 
This substantial gap suggests that accurate localization is particularly important for generating semantically correct repairs, rather than merely producing patches that pass executable validation.

\begin{table}[t]
\centering
\caption{Repair effectiveness under cumulative \toolname{} localization coverage (RQ3).}
\label{tab:rq3-coverage}
\resizebox{.8\columnwidth}{!}{
\begin{tabular}{lrrr}
\toprule
Localization coverage group & Cases & Repair Rate & Patch Correctness \\
\midrule
Top-1 covers ground truth  & 77  & 60/77 (77.92\%)   & 43/77 (55.84\%) \\
Top-3 covers ground truth  & 112 & 85/112 (75.89\%)  & 55/112 (49.11\%) \\
Top-5 covers ground truth  & 126 & 97/126 (76.98\%)  & 62/126 (49.21\%) \\
Top-10 covers ground truth & 140 & 110/140 (78.57\%) & 68/140 (48.57\%) \\
Top-10 misses ground truth & 70  & 34/70 (48.57\%)   & 3/70 (4.29\%) \\
All cases                  & 210 & 144/210 (68.57\%) & 71/210 (33.81\%) \\
\bottomrule
\end{tabular}}
\end{table}

Second, the results show that higher rankings of ground-truth faulty functions are associated with higher patch correctness. 
When the ground-truth function is ranked first, \toolname{} achieves a patch correctness of 55.84\%, compared with 49.11\%, 49.21\%, and 48.57\% for the cumulative Top-3, Top-5, and Top-10 coverage groups, respectively. Meanwhile, repair rate remains relatively stable across these groups (75.89\%–78.57\%). 
These findings suggest that top-ranked fault locations are particularly beneficial for generating semantically correct patches.

\finding{RQ3}{
When the ground-truth faulty function is covered by the Top-10 localization results, \toolname{} achieves a 30.00-percentage-point higher repair rate and a 44.29-percentage-point higher patch correctness than when it is missed. 
These findings highlight the importance of accurate fault localization, particularly for producing semantically correct repairs.
}

\subsection{RQ4: What are the contributions of the major components of \toolname{}?}
\label{sec:ablation}

\textbf{Analysis.} To understand the contribution of individual components to the repair effectiveness of \toolname{}, we conduct an ablation study from two perspectives: knowledge retrieval and the agent-based repair workflow. 
\begin{itemize}
    \item \textit{w/o Semantic Case Retrieval}: Disables the retrieval of historical repair cases to assess the contribution of case-level semantic knowledge to repair planning.
    
    \item \textit{w/o Implementation-Pattern Retrieval}: Disables the retrieval of historical implementation patterns to assess the contribution of reusable code transformations to patch generation.
    
    \item \textit{w/o Planner}: Removes the Planner to assess the contribution of explicit repair hypothesis construction.
    
    \item \textit{w/o Analyst}: Removes the Analyst to assess the contribution of failure analysis in guiding subsequent repair attempts.
    
    \item \textit{w/o Agent-Based Repair}: Replaces the iterative multi-agent repair workflow with direct patch generation. Specifically, the LLM is prompted with the crash report, reproducing test case, localization results, and the complete bodies of the localized functions to generate a patch without iterative refinement.
\end{itemize}
We evaluate all variants on the same 210 Linux kernel bugs and compare their repair rate and patch correctness with those of the full \toolname{}.

\begin{table}[t]
\centering
\caption{Effect of key components on repair effectiveness (RQ4).}
\label{tab:rq4-ablation}
\resizebox{.8\columnwidth}{!}{
\begin{tabular}{lcc}
\toprule
Variant & Repair Rate & Patch Correctness \\
\midrule
\toolname{} & \textbf{144/210 (68.57\%)} & \textbf{71/210 (33.81\%)} \\
w/o \textit{Semantic Case Retrieval} & 113/210 (53.81\%) & 60/210 (28.57\%) \\
w/o \textit{Implementation-Pattern Retrieval} & 118/210 (56.19\%) & 57/210 (27.14\%) \\
\midrule
w/o \textit{Planner}  & 132/210(62.86\%) & 54/210(25.71\%) \\
w/o \textit{Analyst}  & 122/210(58.10\%) & 62/210(29.52\%) \\
w/o \textit{Agent-Based Repair}  & 18/210(8.57\%) & 10/210(4.76\%) \\
\bottomrule
\end{tabular}}
\end{table}

\smallskip
\noindent
\textbf{Results.} Removing semantic case retrieval reduces repair rate from 68.57\% to 53.81\% and patch correctness from 33.81\% to 28.57\%. 
In comparison, removing implementation pattern retrieval reduces the two metrics to 56.19\% and 27.14\%, respectively. 
Interestingly, removing semantic case retrieval leads to a larger reduction in repair rate, whereas removing implementation pattern retrieval has a greater impact on patch correctness. 
These results suggest that historical repair cases are particularly valuable for identifying viable repair directions, while implementation patterns play a greater role in translating repair hypotheses into semantically correct patches. 
The two knowledge sources thus contribute complementary evidence at different stages of repair.

Removing the Planner reduces repair rate to 62.86\% and patch correctness to 25.71\%, with a particularly pronounced reduction in the latter. 
This suggests that explicit repair hypothesis construction is important for generating semantically correct patches. 
Removing the Analyst reduces repair rate to 58.10\% and patch correctness to 29.52\%, highlighting the value of interpreting validation failures to guide subsequent repair attempts. 
Notably, disabling agent-based repair workflow reduces repair rate and patch correctness to only 8.57\% and 4.76\%, respectively. 
This substantial degradation highlights the importance of the coordinated agent-based repair workflow, suggesting that effective Linux kernel repair requires more than direct patch generation from localization results.

\finding{RQ4}{
All ablated components contribute to the repair effectiveness of \toolname{}. 
The two knowledge retrieval mechanisms provide complementary guidance for repair planning and implementation, while the Planner and Analyst contribute to hypothesis construction and failure-driven refinement, respectively. 
The agent-based repair workflow has the largest impact, with its removal reducing repair rate and patch correctness by 87.50\% and 85.92\%, respectively.
}

\section{Discussion}
\label{sec:discussion}

\subsection{Data Leakage Analysis}

The use of historical repair knowledge and pretrained LLMs introduces two potential sources of data leakage: retrieval-side leakage, where future fixes become accessible through the knowledge bases, and model-side contamination, where the underlying LLM may have encountered evaluation bugs or their patches during pretraining.
To mitigate the former, our main evaluation enforces strict temporal filtering on both the case-level semantic and implementation-pattern knowledge bases. Specifically, for each target bug, only repair evidence available before its fixing commit is eligible for retrieval. 
This prevents the retrieval process from directly accessing the target fix or subsequent repair knowledge. 
However, temporal filtering cannot eliminate potential contamination in the pretrained LLM, whose training corpus is not fully observable.
To further assess this threat, we construct an independent evaluation set of 30 syzbot bugs discovered after the reported knowledge cutoff of DeepSeek-V3.2 (March 25, 2025). These cases are excluded from the 210-bug main benchmark, and all approaches are evaluated using the same end-to-end repair setting, with strict temporal filtering retained for \toolname{}. 

\begin{table}[t]
\centering
\caption{Repair effectiveness on post-cutoff Linux kernel bugs.}
\label{tab:discussion-postcutoff-repair}
\resizebox{0.5\columnwidth}{!}{
\begin{tabular}{lrr}
\toprule
Method & Repair Rate & Patch Correctness \\
\midrule
\toolname{} & \textbf{20/30 (66.67\%)} & \textbf{12/30 (40.00\%)} \\
\textit{SWE-agent} & 12/30 (40.00\%) & 7/30 (23.33\%) \\
\agentless{} & 10/30 (33.33\%) & 6/30 (20.00\%) \\
\bottomrule
\end{tabular}}
\end{table}

As shown in Table~\ref{tab:discussion-postcutoff-repair}, \toolname{} achieves a repair rate of 66.67\% (20/30) and patch correctness of 40.00\% (12/30) on the 30 post-cutoff bugs, outperforming \textit{SWE-agent} (40.00\% and 23.33\%) and \agentless{} (33.33\% and 20.00\%) by 26.67–33.34 and 16.67–20.00 percentage points, respectively. 
Notably, its repair rate remains close to that on the main benchmark (68.57\%), while patch correctness is slightly higher (40.00\% versus 33.81\%). 
These results suggest that the effectiveness of \toolname{} is not limited to historical bugs potentially encountered during model pretraining. Although the relatively small sample size and uncertainty about the model's training data prevent us from completely ruling out data contamination, the consistent improvements over both baselines provide additional evidence of \toolname{}'s effectiveness on newly reported Linux kernel bugs.

\subsection{Repair Effectiveness on Multi-Function Bugs}

Multi-function bugs pose additional challenges to automated Linux kernel repair, as their fixes may require coordinated changes across multiple functions to preserve intended program behavior. 
To investigate how repair effectiveness varies with repair scope, we categorize the 210 benchmark bugs according to the number of functions modified in their official patches and evaluate \toolname{} using repair rate and patch correctness.

\begin{table}[t]
\centering
\caption{Repair effectiveness across different numbers of modified functions.}
\label{tab:discussion-multifunction}
\resizebox{0.7\columnwidth}{!}{
\begin{tabular}{crrr}
\toprule
\#Modified functions per patch & Cases & Repair Rate & Patch Correctness \\
\midrule
1 & 162 & 113/162 (69.75\%) & 61/162 (37.65\%) \\
2 & 31 & 22/31 (70.97\%) & 8/31 (25.81\%) \\
3+ & 17 & 9/17 (52.94\%) & 2/17 (11.76\%) \\
\bottomrule
\end{tabular}}
\end{table}

As shown in Table~9, 48 of the 210 bugs (22.86\%) involve modifications to multiple functions. \toolname{} achieves comparable repair rates for single-function (69.75\%) and two-function bugs (70.97\%), but performance drops to 52.94\% for bugs involving three or more functions. More notably, patch correctness decreases from 37.65\% for single-function bugs to 25.81\% and 11.76\% for two-function and three-or-more-function bugs, respectively. Overall, \toolname{} produces only 10 semantically correct repairs among the 48 multi-function bugs (20.83\%). 
These findings suggest that, while \toolname{} can often eliminate observable failures in multi-function cases, producing semantically correct patches becomes increasingly challenging as repair scope expands. 
This highlights the need for more effective cross-function reasoning and coordinated patch generation, although the limited number of cases involving three or more functions warrants caution in generalizing this trend.

\subsection{Cost Analysis}
To assess the practical cost of automated Linux kernel repair, we compare \toolname{} with \textit{SWE-agent} and \agentless{} in terms of average token consumption and wall-clock time across 210 benchmark cases. All approaches operate without ground-truth fault locations and use the same kernel-specific patch validation pipeline.

\toolname{} consumes an average of 346.10K tokens per bug, comparable to \textit{SWE-agent} (342.60K), but requires 21.8\% more execution time (1,867.20s versus 1,533.20s). Compared with \agentless{}, it consumes 2.13× more tokens and takes 34.7\% longer. However, when normalized by the number of semantically correct repairs, \toolname{} requires approximately 1.02 million tokens per correct repair, compared with 1.31 million for \agentless{} and 2.48 million for \textit{SWE-agent}. These results indicate that, despite higher per-case computational costs, \toolname{} achieves better aggregate token efficiency in producing correct repairs, highlighting the trade-off between repair effectiveness and execution overhead.

\subsection{Failure Analysis}
\label{sec:failure-analysis}

To better understand the remaining challenges, we examine the 66 bugs for which \toolname{} fails to generate a validation-passing patch. 
Among them, 36 bugs have none of the developer-modified functions covered by the Top-10 localization candidates, highlighting insufficient localization coverage as a potential barrier to successful repair. For the remaining 30 bugs, despite covering at least one developer-modified function, \toolname{} still fails to generate a validation-passing patch. We categorize these cases into five types according to their repair requirements: (I) \textbf{Input validation and data constraints (8 cases).} These repairs require enforcing input constraints, numeric bounds, or data representation requirements; 
\textbf{(II) Subsystem state and API contracts (8 cases).} These repairs require correctly interpreting subsystem state or adhering to kernel-specific API contracts;
\textbf{(III) Resource ownership and cleanup (6 cases).}
These repairs require reasoning about resource ownership, reference transfers, and release responsibilities across execution paths;
\noindent\textbf{(IV) Synchronization and initialization order (6 cases).}
These repairs require enforcing synchronization constraints or execution ordering;
and (V) \noindent\textbf{Unnecessary kernel warnings (2 cases).}
These repairs require distinguishing unnecessary warnings from legitimate error handling.






\begin{figure}[t]
    \centering
    \includegraphics[width=.7\columnwidth]{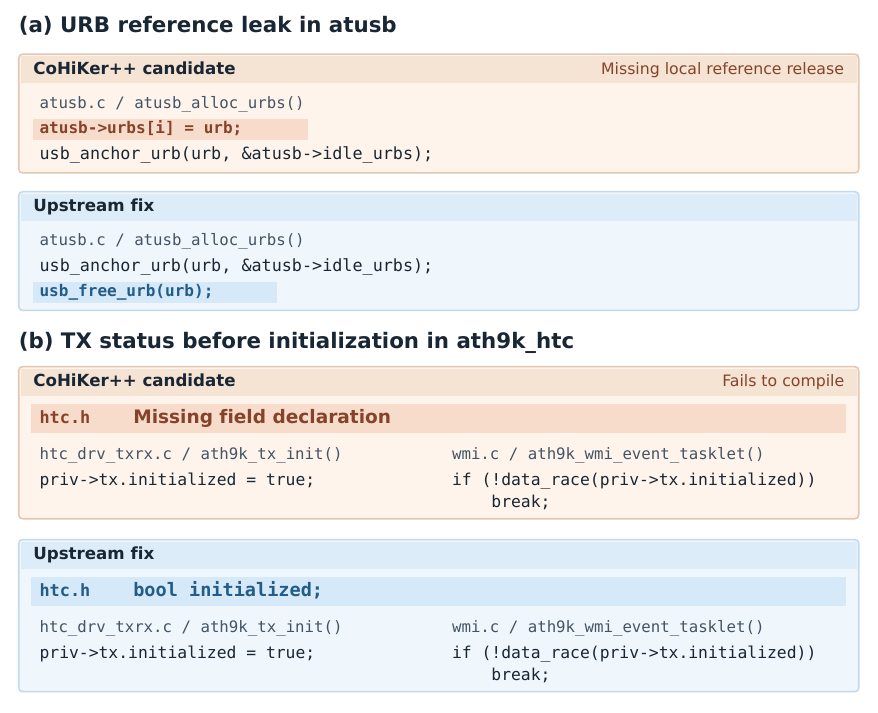}
    \caption{Code excerpts from \toolname{} candidates and their upstream fixes for two unsuccessful repairs.}
    \Description{Two pairs of code excerpts compare a generated candidate with its upstream fix. In atusb, the candidate stores the URB pointer but omits the release of its local reference after anchoring. In ath9k\_htc, both patches set and check a readiness flag, but only the upstream fix declares the flag in htc.h.}
    \label{fig:failure-case-patches}
\end{figure}

To further understand why repair fails despite localization coverage, we examine two representative cases in which retrieved historical knowledge provides plausible repair guidance but fails to translate into a validation-passing patch. Figure~\ref{fig:failure-case-patches} compares the generated candidates with their corresponding upstream fixes.

\textbf{Case 1: Incorrect adaptation of historical repair knowledge.}
For a URB reference leak in the \texttt{atusb} USB driver, \toolname{} ranks the faulty function, \texttt{atusb\_alloc\_urbs()}, first. The retrieved historical cases suggest cleanup after partial allocation failures, guiding \toolname{} to retain the allocated URB pointer for subsequent cleanup. However, the actual leak occurs along the successful allocation path. Anchoring a URB acquires an additional reference, requiring the allocator to release its original reference. As shown in Figure~\ref{fig:failure-case-patches}(a), the upstream fix releases this reference through \texttt{usb\_free\_urb()} immediately after anchoring, whereas the generated patch omits this operation. This case illustrates that historical repair knowledge, although relevant at the resource-management level, may be misapplied without accurately reasoning about the target execution path and API semantics.

\textbf{Case 2: Incomplete coordination of dependent code modifications.}
In the \texttt{ath9k\_htc} wireless driver, an asynchronous callback may process a transmit-status event before transmit initialization completes. \toolname{} successfully localizes both the initialization function and the event handler, and the retrieved implementation pattern suggests using a readiness flag to defer premature event handling. 
As shown in Figure~\ref{fig:failure-case-patches}(b), the generated patch correctly introduces the flag assignment and corresponding check but fails to declare the flag in the associated data structure, resulting in a compilation failure. 
The upstream fix additionally declares the \texttt{initialized} field in \texttt{htc.h}. 
This case illustrates that identifying an appropriate repair strategy does not necessarily ensure complete and consistent modifications across dependent code locations.

These failures explicitly highlight two potential opportunities for improving \toolname{}: (1) context-aware knowledge adaptation that verifies the applicability of historical repair strategies against target-specific execution paths and API semantics, and (2) dependency-aware patch generation that ensures the completeness and consistency of coordinated modifications across functions, files, and data structures.

\section{Threats to Validity}
\noindent\textbf{External Validity.}
The generalizability of our findings may be limited by the evaluation subjects. Although our benchmark includes 210 reproducible Linux kernel bugs collected from KGYM and syzbot, these bugs may not fully represent the diversity of faults encountered in real-world kernel development. 
Moreover, our evaluation focuses on the Linux kernel, and the effectiveness of \toolname{} on other systems or programming languages remains uncertain. 
Therefore, broader evaluations across different kernel versions, fault categories, and software systems are needed in future work.

\smallskip
\noindent\textbf{Internal Validity.}
The main threat to internal validity concerns potential information leakage and implementation-related confounding factors. Although historical repair knowledge is temporally filtered to exclude future fixes, we cannot completely rule out the possibility that evaluation bugs or their patches appeared in the pretraining data of the underlying LLMs.
We mitigate this concern through an additional evaluation on bugs reported after the model's documented training cutoff.
Furthermore, differences in agent architectures, prompting strategies, and tool interactions may influence comparisons with existing repair approaches. We use the same benchmark and evaluation criteria across approaches, but these differences cannot be entirely eliminated. 
Finally, the retrieval weights, candidate cutoffs, and agent configurations may affect performance. Our component analyses help assess the contribution of major design choices, although they do not exhaustively cover all parameter settings.

\smallskip
\noindent\textbf{Construct Validity.}
This threat primarily concerns whether the adopted metrics accurately reflect fault localization and repair effectiveness.
To mitigate these concerns, we follow established evaluation practices in prior studies, using Top@$k$ accuracy for fault localization and repair rate and patch correctness for automated repair. 
In particular, we distinguish patches that pass executable validation from those that semantically resolve the underlying bugs, avoiding reliance on validation success alone.
Moreover, to reduce subjectivity in assessing patch correctness, we employ independent assessments and quantify inter-rater agreement to evaluate their consistency.

\section{Related Work}
\label{sec:related_work}

\textbf{LLM-Based Fault Localization.}
Traditional fault localization techniques can be broadly grouped into execution-based and information retrieval-based approaches. Execution-based approaches, such as spectrum-based fault localization (SBFL)~\cite{zou2019empirical, wen2019historical} and mutation-based fault localization (MBFL)~\cite{jia2010analysis, moon2014ask, papadakis2015metallaxis}, identify suspicious program elements by analyzing execution discrepancies between passing and failing tests or the effects of program mutations. Information retrieval-based fault localization (IRFL) instead ranks suspicious code based on its textual relevance to bug reports~\cite{xia2023information,zhang2019finelocator,chen2021pathidea,razzaq2021boostnsift, wang2025survey}.

LLM-based fault localization leverages the reasoning capabilities of LLMs to identify suspicious code beyond conventional statistical and textual matching. 
Early studies prompt LLMs with source code and error logs to identify buggy lines~\cite{wu2023large}, train lightweight adapters to estimate line-level suspiciousness~\cite{yang2024large}, or incorporate spectrum information and test execution results into LLM reasoning~\cite{widyasari2024demystifying}. However, their reliance on directly supplied code limits their scalability to large codebases. To address this limitation, AutoFL~\cite{kang2024quantitative} employs function calling to inspect covered methods, while FlexFL~\cite{xu2025flexfl} and SoapFL~\cite{qin2025s} leverage LLM agents to narrow the search space using traditional localization results and dynamic execution information, respectively. Agentless~\cite{xia2024agentless} adopts a hierarchical strategy to progressively identify suspicious files, functions, and edit locations. Specifically targeting Linux kernel faults, LinuxFL+~\cite{zhou2025benchmarking} combines agent-based code exploration with contextual reranking. In contrast, \toolname{} leverages contrastive reasoning over passing and failing executions to identify suspicious code and uncover underlying failure mechanisms, providing root-cause evidence for subsequent repair.

\smallskip
\noindent
\textbf{LLM-Based Fault Repair.}
LLM-based automated program repair (APR) has evolved from direct patch generation toward context-aware and agent-based repair. Early approaches primarily generate patches from buggy code and fault-related information, while ChatRepair~\cite{xia2023chatrepair} incorporates test execution feedback to iteratively refine candidate patches through conversational interactions. 
Repository-level repair approaches further incorporate structured workflows and autonomous code exploration. Agentless~\cite{xia2024agentless} integrates hierarchical fault localization with patch generation, while AutoCodeRover~\cite{zhang2024autocoderover} employs structure-aware code search to retrieve relevant repair context. RepairAgent~\cite{bouzenia2025repairagent} equips LLMs with repair-specific tools to autonomously gather repair ingredients, generate patches, and validate fixes. SWE-agent~\cite{yang2024swe} introduces an agent-computer interface to facilitate repository exploration, code modification, and test execution.

Recent studies have begun exploring LLM-based fault repair specifically for the Linux kernel. 
kAgent~\cite{mathai2025crashfixer} employs hypothesis-driven reasoning and kernel execution feedback to iteratively generate and validate patches. 
PatchAdvisor~\cite{bai2026patchadvisor} exploits historical patch evolution and reviewer feedback through retrieval-based memory and a fine-tuned diagnostic advisor to guide agents toward reviewer-aligned patches. 
Unlike these approaches, \toolname{} explicitly connects fault localization and repair by integrating contrastive root-cause evidence with two complementary forms of historical repair knowledge: case-level semantic knowledge for repair hypothesis construction and implementation-pattern syntactic knowledge for patch generation. 
A coordinated multi-agent workflow further refines repair hypotheses and candidate patches through kernel validation feedback.

\section{Conclusion}

We present \toolname{}, an end-to-end Linux kernel fault localization and repair framework that extends contrastive root-cause reasoning to automated patch generation. 
By integrating complementary historical repair knowledge with a coordinated multi-agent workflow, \toolname{} translates localization evidence into repair hypotheses, generates context-grounded patches, and iteratively refines them through validation feedback. 
We evaluate \toolname{} on 210 reproducible Linux kernel bugs without ground-truth fault locations. 
Experimental results demonstrate its effectiveness in both fault localization and repair, achieving a 77.78\% improvement in repair rate over Agentless and a 144.83\% improvement in patch correctness over SWE-agent. 
Additional analyses demonstrate the contributions of its key components and its effectiveness on newly reported kernel bugs. 
Overall, our findings highlight the value of integrating root-cause evidence, historical repair knowledge, and iterative validation for automated Linux kernel repair.

\section*{Acknowledgements}
This work is supported by National Key Research and Development Program of China (No. 2024YFB4506300), and National Natural Science Foundation of China (6260072147).

\bibliographystyle{ACM-Reference-Format}
\bibliography{reference}


\end{document}